\newif\ifaps
\IfFileExists{revtex4-2.cls}{\apstrue}{\apsfalse}
\ifaps
\documentclass[aps,pra,reprint,letterpaper,amsmath,amssymb,floatfix]{revtex4-2}
\else
\documentclass[10pt,letterpaper,twocolumn]{article}
\usepackage[margin=0.78in,columnsep=0.28in]{geometry}
\usepackage[numbers,sort&compress]{natbib}
\usepackage[font=small,labelfont=bf]{caption}
\usepackage{abstract}

\fi
\usepackage[T1]{fontenc}
\IfFileExists{lmodern.sty}{\usepackage{lmodern}}{}
\usepackage{amsmath,amssymb,graphicx}
\IfFileExists{microtype.sty}{\usepackage{microtype}}{}
\usepackage[colorlinks=true,linkcolor=blue,citecolor=blue,urlcolor=blue]{hyperref}
\newcommand{\BI}{B_{\mathrm I}}
\newcommand{\BII}{B_{\mathrm{II}}}
\newcommand{\THH}{T_{\mathrm{HH}}}
\newcommand{\DHH}{D_{\mathrm{HH}}}
\newcommand{\mytitle}{Radial structure and redistribution of Gaussian discord in the quantum atmosphere}
\newcommand{\myabstract}{Previous studies of the Schwarzschild quantum atmosphere have found that quantum resources such as geometric discord, entanglement, and coherence attain extrema near the radius of maximum local effective temperature. We show that Gaussian discord can have two equal maxima, one on each side of the temperature peak. We consider a two-mode squeezed vacuum shared by Alice and Bob and model the effect of the atmosphere on Bob's mode by a quantum-limited Gaussian amplifier. For a measurement on the partner mode, the discord with Alice peaks at a unique occupation. At fixed proper frequency, two radii can give this same occupation. As the radius increases, the ordering of the two directional discords can reverse twice. The two effects can occur separately. Only one value of the initial squeezing allows the two peaks to coincide with the two reversals. The total correlation between Alice and the partner peaks at the temperature maximum, precisely at the minimum between the two discord peaks. At every radius, its gain exactly compensates for the loss of discord between Alice and Bob evaluated for a measurement on Bob's mode.}
\hypersetup{pdftitle={Radial peak splitting and measurement asymmetry of Gaussian quantum discord in a model of the Schwarzschild quantum atmosphere},pdfauthor={Siwei Li and Xiaofen Huang}}
\begin{document}
\title{\textbf{\mytitle}}
\ifaps
\author{Siwei Li}
\author{Xiaofen Huang}
\email{huangxf1206@163.com}
\affiliation{School of Mathematics and Statistics, Hainan Normal University, Haikou 571158, China}
\begin{abstract}\myabstract\end{abstract}
\maketitle
\else
\author{Siwei Li and Xiaofen Huang\\[2pt]{\small School of Mathematics and Statistics, Hainan Normal University, Haikou 571158, China}\\{\small\texttt{huangxf1206@163.com}}}
\date{}
\twocolumn[\begin{@twocolumnfalse}\maketitle
\begin{onecolabstract}\myabstract\end{onecolabstract}\vspace{1em}\end{@twocolumnfalse}]
\fi

\section{Introduction}
Hawking radiation entangles outgoing quanta with modes behind the event horizon~\cite{hawking1975cmp,Damour:1976:PRD,hawking1976prd,bombelli1986}. The usual derivation relates field modes across the horizon in the region $r-r_h\ll r_h$~\cite{hawking1975cmp,hawking1976prd,unruh1977prd}. From the luminosity and stress tensor, Giddings argued that the effective emission region extends a distance of order $r_h$ outside the horizon~\cite{giddings2016hawking}. In the dimensionally reduced Schwarzschild model of Eune and Kim, the local effective temperature vanishes at the horizon, reaches a maximum in the quantum atmosphere, and approaches the Hawking temperature at infinity~\cite{eune2019}.

Quantum discord measures the loss of mutual information under an optimal local measurement~\cite{ollivier2001quantum}. It can be nonzero in separable states~\cite{li2008classical,luo2008using} and has operational interpretations in remote state preparation, information processing, and entanglement distribution~\cite{quantum_discord_resource_remote_state_preparation,observing_operational_significance_discord_consumption,quantum_discord_bounds_distributed_entanglement}. The optimization is tractable for certain two-qubit states~\cite{quantum_discord_two_qubit_systems,quantum_discord_geometry_bell_diagonal,quantum_discord_x_states_one_variable,analytical_formula_quantum_discord_two_qubit_x} but is NP-hard in general~\cite{computing_quantum_discord_np_complete}. For Gaussian states, Gaussian discord can be evaluated directly from the covariance matrix~\cite{gaositaizhongdeliangziyujingdianguanlian,giorda_paris_2010}. In pure tripartite states, the distribution of discord among subsystems~\cite{radhakrishnan2020multipartite,exploring_multipartite_quantum_correlations_square_discord,quantum_discord_multiqubit_systems,monogamy_deficit_quantum_correlations_multipartite,conditions_monogamy_quantum_correlations_ghz_w} is related to the entanglement of formation of the reduced pairs~\cite{KoashiWinter2004,Fanchini2011,OlivaresParis2012}.
In noninertial frames and curved spacetime, the entanglement~\cite{zhang2025entanglement,liu2025entanglement,liu2023fermionic,wang2020genuine,mi2024impact,Alsing2006Dirac,MartinMartinez2009Fermionic,Bruschi2010Unruh,Ahmadi2016Gaussian,HuangLiu2025Entanglement} and coherence~\cite{li2025multiqubit,wu2021quantum,liao2025quantum,Ding2018NoninertialCoherence,Wu2019GaussianCoherence,Du2024RelativisticCoherence,Kaczmarek2025AtmosphereCoherence} available to observers depend on which field modes they can access. Related studies have examined how acceleration and Hawking radiation affect Bell nonlocality~\cite{mi2025genuine,zhang2023hawking,Friis2011Bell,Xu2014HawkingBell,WuZeng2022TripartiteBell}, entropic uncertainty~\cite{Wang2024Entropic,Feng2015HawkingUncertainty,Wang2017NoninertialUncertainty,Huang2018HolevoUncertainty,Joyia2025HawkingUncertainty}, and steering~\cite{wu2025fermionic,wu2025gaussian,liu2018influence,Wang2016GaussianSteering,Gong2022LocalizedSteering,Wu2023ClassifyingGaussian,Wu2024MultiHorizonSteering,Wu2022Fermionic}. For quantum discord, the response to a change in temperature can depend on which mode is measured~\cite{Datta2009AcceleratedDiscord,Wang2010NoninertialDiscord,Brown2012NoninertialDiscord,Qiang2015DiracDiscord,huang2026}. Wu \emph{et al.}\ showed that the two directions of Gaussian discord between the accessible modes approach different limits at high temperature~\cite{Wu2023}.
In the Schwarzschild quantum atmosphere, the local effective temperature first rises and then falls with distance from the horizon. A correlation that varies monotonically with this temperature therefore has a radial extremum where the temperature peaks. Zhang \emph{et al.}\ found that, at this radius, entanglement between the accessible modes is weakest and entanglement with the partner mode is strongest~\cite{zhang2025entanglement}. Kaczmarek \emph{et al.}\ found a minimum of measurement-induced nonlocality near the temperature maximum~\cite{Kaczmarek2024MIN,Kaczmarek2026AtmosphereBell}. The extrema of geometric discord~\cite{LiHuang2026Geometric} and tripartite correlations~\cite{Zhang2026Tripartite} occur nearby. For continuous variables, Liu, Wen, and Wang found a minimum of Gaussian coherence for the accessible pair and a maximum for the two Hawking modes in the same region~\cite{liu_wen_wang_2026}.
These studies suggest that quantum resources attain their extrema at the radius where the local effective temperature of the quantum atmosphere reaches its maximum. Is this seemingly natural correspondence universal? 

To address this question, we investigate the radial dependence of Gaussian quantum discord in both measurement directions for all three pairs of modes in the Schwarzschild quantum atmosphere. Alice and Bob initially share a two-mode squeezed vacuum~\cite{Einstein1935EPR,Braunstein2005RMP}. A Gaussian amplifier couples Bob's mode to a vacuum mode~\cite{weedbrook_2012_gaussian,grochowski_2017_relativistic,dbski_2018_multimode,Wang2016GaussianSteering}. We examine how Alice's correlations are redistributed between the two outputs as Bob's distance from the horizon varies. At fixed proper frequency, the discord between Alice and the partner increases monotonically with temperature when Alice's mode is measured. Measuring the partner gives a different result. The discord peaks at an intermediate temperature, which the atmosphere can reach at two distinct radii.

\section{Hawking radiation and Gaussian quantum discord}

\subsection{The Hawking transformation}\label{sec:hawking}
We use units $G=\hbar=c=k_B=1$. The Schwarzschild metric is
\begin{equation}
	ds^2=-f\,dt^2+dr^2/f+r^2d\Omega^2,
\end{equation}
where $f=1-r_h/r$ and $r_h=2M$~\cite{Martinez:2010:entanglement_blackhole}.

For a massless scalar field, $\Box_g\Phi=0$. Near the horizon the radial equation reduces to the free wave equation in the tortoise coordinate. An outgoing mode of positive Killing frequency $\omega_\infty$ is proportional to $e^{-i\omega_\infty u}$, where $u=t-r_*$ and $r_*=r+r_h\ln|r/r_h-1|$. The exterior Kruskal coordinate is proportional to $-e^{-u/(2r_h)}$. Analytic continuation through the lower half of the complex Kruskal plane gives the relative amplitude $e^{-\omega_\infty/(2T_H)}$ between the exterior mode and the conjugate partner mode, with $T_H=(4\pi r_h)^{-1}$~\cite{Damour:1976:PRD,Pan2008Hawking}. Suppressing the angular labels, the corresponding two-mode vacuum takes the form~\cite{Pan2008Hawking,Wu2022Npartite}
\begin{equation}
 |0\rangle_{\mathrm K}=\frac{1}{\sqrt{1+k_H}}
 \sum_{j=0}^\infty\!\left(\frac{k_H}{1+k_H}\right)^{j/2}
 |j\rangle_{\mathrm I}|j\rangle_{\mathrm{II}},
\end{equation}
Here $k_H=[\exp(\omega_\infty/T_H)-1]^{-1}$ is independent of radius at fixed Killing frequency.

\subsection{Gaussian states and Gaussian discord}
A Gaussian state has a Gaussian characteristic function
$\chi_\rho(\boldsymbol z)=\operatorname{Tr}[\rho\exp(i\hat{\boldsymbol R}^{\mathrm T}\boldsymbol z)]$,
where $\hat{\boldsymbol R}$ collects the canonical quadratures. Its first moments are $\bar{\boldsymbol d}=\langle\hat{\boldsymbol R}\rangle$. With $\Delta\hat R_i=\hat R_i-\bar d_i$, the covariance is
\begin{equation}
 \sigma_{ij}=\tfrac12\langle
 \Delta\hat R_i\Delta\hat R_j+\Delta\hat R_j\Delta\hat R_i\rangle .
\end{equation}
In units with $\hbar=1$, $\sigma+i\Omega/2\geq0$, where $\Omega$ is the direct sum of the single-mode symplectic forms~\cite{Simon1994QNM}. Local displacements leave the correlations unchanged, so we set the first moments to zero.

For a two-mode Gaussian state in standard form, write
\begin{equation}
 \sigma_{AB}=
 \begin{pmatrix}
  \mathcal A&\mathcal C\\
  \mathcal C^{\mathrm T}&\mathcal B
 \end{pmatrix}.
 \label{eq:cov_sts}
\end{equation}
Here $\mathcal A=\operatorname{diag}(a,a)$, $\mathcal B=\operatorname{diag}(b,b)$ and $\mathcal C=\operatorname{diag}(c_1,c_2)$. The covariance invariants are
\begin{align}
 \lambda_1&=\det\mathcal A,\qquad \lambda_2=\det\mathcal B,\nonumber\\
 \lambda_3&=\det\mathcal C,\qquad \lambda_4=\det\sigma_{AB}.
\end{align}
With $\Delta_\sigma=\lambda_1+\lambda_2+2\lambda_3$, the symplectic eigenvalues are
\begin{equation}
 \nu_\pm^2=\frac{\Delta_\sigma\pm\sqrt{\Delta_\sigma^2-4\lambda_4}}{2}.
 \label{eq:d_pm_def}
\end{equation}
A single-mode Gaussian measurement on $B$ is characterized by a Gaussian POVM seed with covariance matrix
\begin{equation}
 \sigma_M=\begin{pmatrix}\alpha&\gamma\\\gamma&\beta\end{pmatrix},
 \qquad \alpha\beta-\gamma^2\geq\tfrac14,
\end{equation}
with $\alpha,\beta>0$ and $\gamma\in\mathbb R$. The conditional covariance of $A$ is
\begin{equation}
 \sigma_P=\mathcal A-\mathcal C(\mathcal B+\sigma_M)^{-1}\mathcal C^{\mathrm T}.
 \label{eq:schur_complement}
\end{equation}
We define the von Neumann entropy of a state $\rho$ by
\begin{equation}
 S(\rho)=-\operatorname{Tr}(\rho\ln\rho).
 \label{eq:entropy_definition}
\end{equation}
For a Gaussian state, $S(\rho)$ is the sum of $h(\nu)$ over its symplectic eigenvalues, where
\begin{align}
 h(x)={}\left(x+\tfrac12\right)\ln\left(x+\tfrac12\right)-\left(x-\tfrac12\right)\ln\left(x-\tfrac12\right),
 \label{eq:h_function}
\end{align}
with $h(1/2)=0$ by continuity. For a single-mode Gaussian state with covariance $\sigma_X$, the symplectic eigenvalue is $\sqrt{\det\sigma_X}$. With the measurement performed on $B$, the Gaussian discord is~\cite{giorda_paris_2010,gaositaizhongdeliangziyujingdianguanlian}
\begin{align}
 D(A|B)={}h(\sqrt{\lambda_2})-h(\nu_-)-h(\nu_+)
 +\inf_{\sigma_M}h\bigl(\sqrt{\det\sigma_P}\bigr).
 \label{eq:gaussian_discordyiban}
\end{align}

The states considered in this work satisfy $|c_1|=|c_2|=c$. Adding noise to the measurement increases $\sigma_P$ in the matrix order, so it suffices to consider pure seeds,
\begin{equation}
 \sigma_M=R(\psi)\operatorname{diag}(e^{2\eta},e^{-2\eta})
	R^{\mathrm T}(\psi)/2.
\end{equation}
The rotation $R(\psi)$ drops out of $\det\sigma_P$ because the local blocks are isotropic and $\mathcal C^{\mathrm T}\mathcal C=c^2I_2$. In terms of $\zeta=\cosh(2\eta)$,
\begin{equation}
	\frac{\mathrm d\det\sigma_P}{\mathrm d\zeta}
	=
	\frac{c^2[a(b^2-1/4)-bc^2]}
	{(b^2+b\zeta+1/4)^2}
	\geq0.
\end{equation}
For $b>1/2$, the real part of the Schur complement of the second mode in $\sigma_{AB}+i\Omega/2\geq0$ gives $a\geq bc^2/(b^2-1/4)$. At $b=1/2$ that mode is pure and $c=0$. The minimum is attained at $\zeta=1$, i.e., by heterodyne detection. Substituting $\sigma_P=[a-c^2/(b+1/2)]I_2$ and $c^2=|\lambda_3|$ gives
\begin{equation}
	\begin{split}
		D(A|B) &= h(\sqrt{\lambda_2})-h(\nu_-)-h(\nu_+)\\
		&\quad+h\left(
		\frac{\sqrt{\lambda_1}
			+2\sqrt{\lambda_1\lambda_2}
			-2|\lambda_3|}
		{1+2\sqrt{\lambda_2}}
		\right).
	\end{split}
	\label{eq:quantum_discord_sts}
\end{equation}
Interchanging $\lambda_1$ and $\lambda_2$ gives $D(B|A)$.
\section{Dynamics of Gaussian discord in the quantum atmosphere}

\subsection{Effective Gaussian channel in the atmosphere}\label{sec:channel}
\begin{figure*}[!tp]
\centering\includegraphics[width=.94\textwidth]{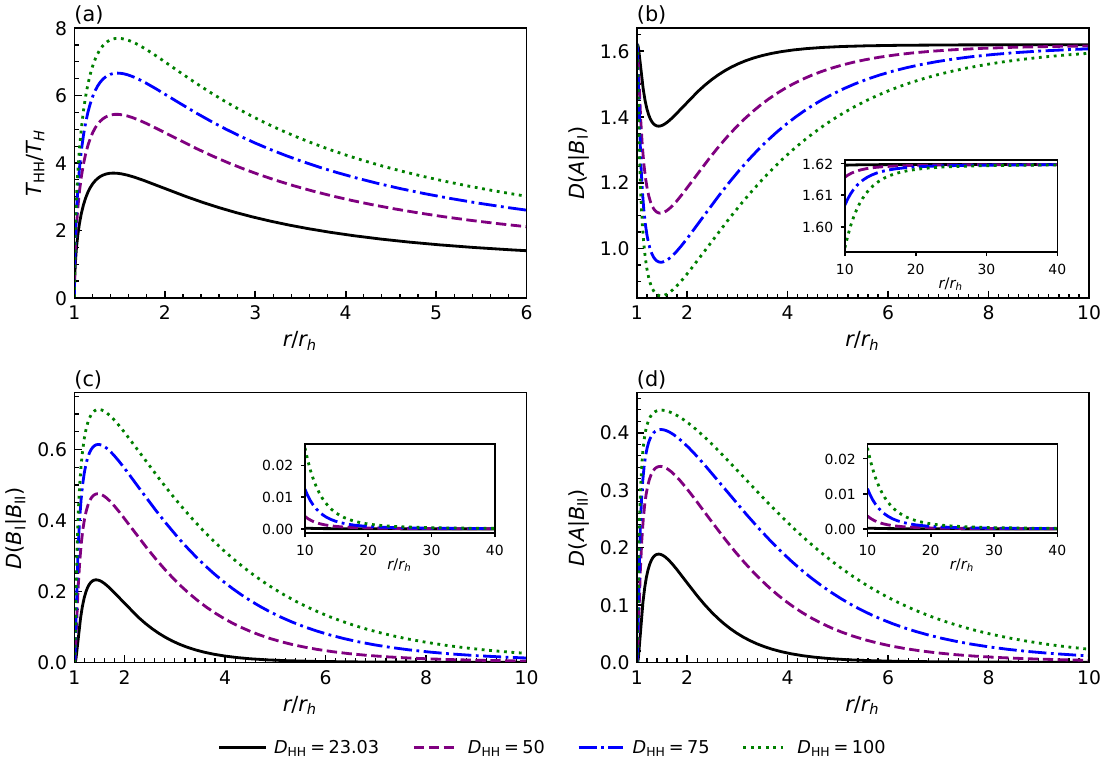}
\caption{Radial profiles for $\DHH=23.03,50,75,100$. (a) Effective temperature. (b) $D(A|\BI)$, (c) $D(\BI|\BII)$, and (d) $D(A|\BII)$ at $s=1$ and $\omega r_h=1$.}\label{fig:profiles}
\end{figure*}

For the radial dependence we adopt the effective temperature obtained by Eune and Kim for the Hartle--Hawking state in the reduced Schwarzschild geometry~\cite{eune2019},
\begin{align}
 \THH(r)={}&T_H\sqrt{1-\frac{r_h}{r}}\,
 \biggl\{1+2\frac{r_h}{r}
 +\left(\frac{r_h}{r}\right)^2 \nonumber\\
 &\times\left[9+4\DHH+36\ln\left(\frac{r_h}{r}\right)\right]\biggr\}^{1/2}.
 \label{eq:THH}
\end{align}
The trace anomaly modifies the Stefan--Boltzmann law relating this temperature to the renormalized stress tensor. The boundary conditions leave $\DHH$ undetermined. For $\DHH\geq D_c\simeq23.03$, $\THH$ rises from zero at the horizon to a single maximum at $1.43\lesssim r_{\rm peak}/r_h<1.5$ and decreases toward $T_H$ [Fig.~\ref{fig:profiles}(a)]~\cite{eune2019}. The equilibrium state has zero net flux. In the same model the outgoing contribution in the Unruh state has this profile when the integration constants agree~\cite{eune2019}.

An energy density alone does not fix the occupation at each frequency. We assign a reference spectrum by matching the energy density of a free massless Bose gas in one spatial dimension to the thermal energy density per scalar species,
\begin{equation}
 u_{\rm th}(r)=\epsilon(r)+\tfrac12\langle T^\mu{}_{\mu}(r)\rangle
                 =\frac{\pi}{6}\THH^2(r).\label{eq:energy}
\end{equation}
Here $\epsilon$ is the proper energy density at the instant an observer is released from rest at $r$, and $\langle T^\mu{}_{\mu}\rangle$ is the trace of the renormalized stress tensor per species~\cite{eune2019}. Counting both directions of propagation gives $d\nu/\pi$ modes per unit proper length. For a given mean occupation $N_\nu$, a thermal mode has the largest entropy, $h(1/2+N_\nu)$. At fixed energy density and unconstrained particle number, the variational condition is~\cite{Jaynes1957}
\begin{equation}
 \delta\!\int_0^\infty\frac{d\nu}{\pi}
 [h(1/2+N_\nu)-\beta_{\rm th}\nu N_\nu]=0,
\end{equation}
so that $h'(1/2+N_\nu)=\beta_{\rm th}\nu$. Strict concavity of $h$ then yields $N_\nu=(e^{\beta_{\rm th}\nu}-1)^{-1}$, with energy density
\begin{equation}
 \int_0^\infty\frac{d\nu}{\pi}\,\frac{\nu}{e^{\beta_{\rm th}\nu}-1}
 =\frac{\pi}{6\beta_{\rm th}^2}.
\end{equation}
Matching this result to Eq.~\eqref{eq:energy} sets $\beta_{\rm th}^{-1}=\THH(r)$. At proper frequency $\omega>0$, the reference occupation is therefore
\begin{equation}
 k(r)=\frac{1}{\exp[\omega/\THH(r)]-1}.\label{eq:effective_channel}
\end{equation}
At fixed proper frequency $\omega$, $dk/d\THH=\omega k(1+k)/\THH^2>0$. The occupation rises from zero to $k_{\max}=k(r_{\rm peak})$ and falls toward $k_\infty=[\exp(4\pi\omega r_h)-1]^{-1}$, independent of $\DHH$.

\begin{figure}[!htbp]
\centering\includegraphics[width=\linewidth]{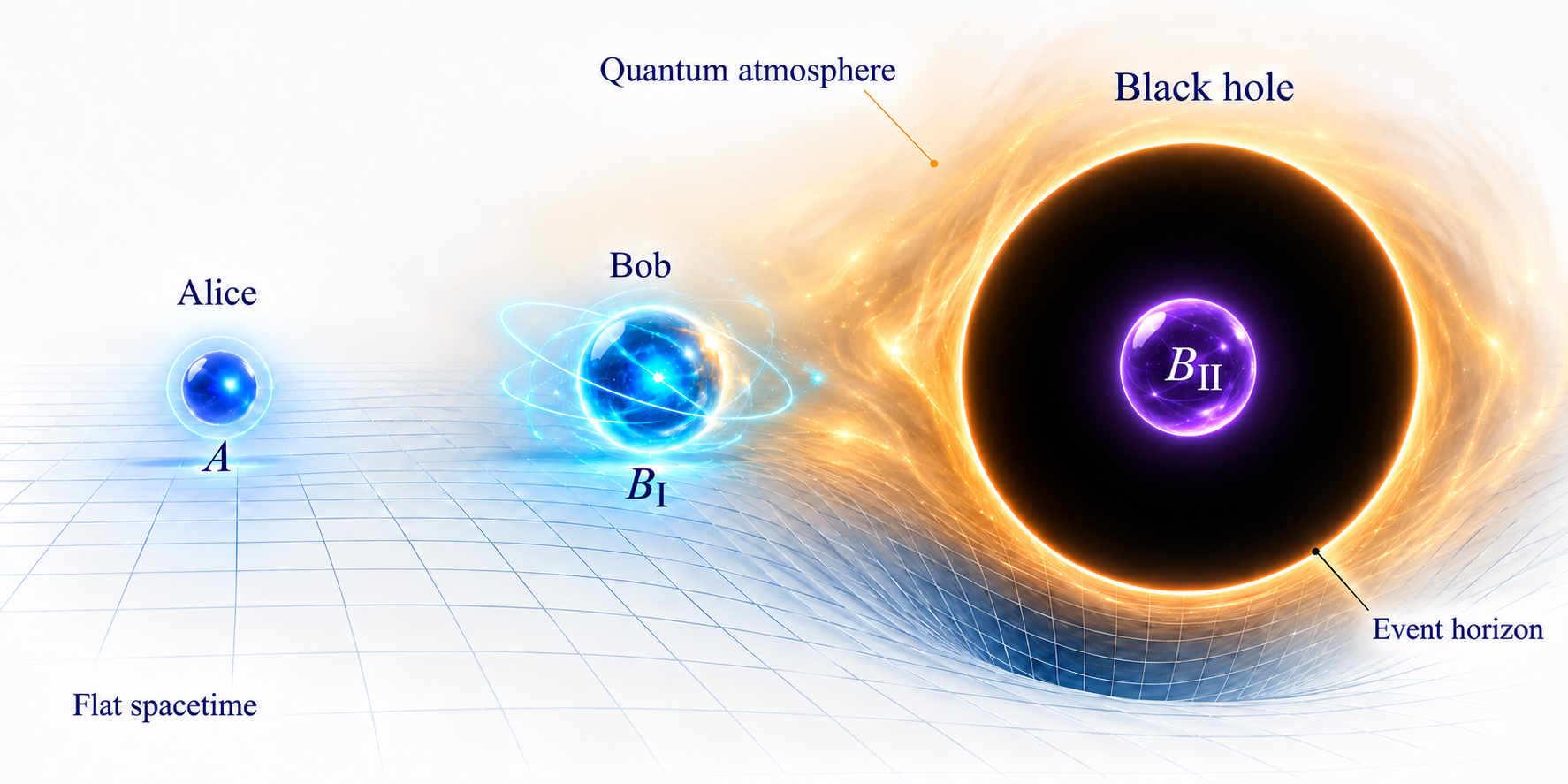}
\caption{Alice retains mode $A$ far from the black hole. Bob samples $\BI$ at a fixed exterior radius. The position of $\BII$ inside the horizon represents the analogy with the Hawking pair. In Eq.~\eqref{eq:channel} it is the second output of the amplifier.}\label{fig:setup}
\end{figure}

We use the two-mode structure of Sec.~\ref{sec:hawking} to model Bob's mode by a quantum-limited phase-insensitive Gaussian amplifier~\cite{weedbrook_2012_gaussian,Wang2016GaussianSteering}. We choose the gain so that a vacuum signal gives the occupation in Eq.~\eqref{eq:effective_channel}. For an input $b$ and an independent vacuum mode $e$, the outputs are
\begin{align}
 b_{\rm I}&=\sqrt{1+k}\,b+\sqrt{k}\,e^\dagger,\nonumber\\
 b_{\rm II}&=\sqrt{1+k}\,e+\sqrt{k}\,b^\dagger.\label{eq:channel}
\end{align}
The gain $1+k$ tends to unity as $r\to r_h^+$. Bob has access only to $\BI$ (Fig.~\ref{fig:setup}). We evaluate discord for measurements on $\BII$ as a property of the joint state. For a signal of mean occupation $\sinh^2s$, the amplifier produces $\sinh^2s+k\cosh^2s$ quanta in $\BI$. Random Gaussian displacements calibrated to the same vacuum output give $\sinh^2s+k$, without the stimulated contribution $k\sinh^2s$. We neglect greybody scattering, frequency mixing, and backreaction.

Each radius corresponds to a separate preparation at the same proper frequency $\omega$. A mode of fixed Killing frequency $\omega_\infty$ would instead have local frequency $\omega_\infty/\sqrt f$. In four dimensions a static detector in the Hartle--Hawking state obeys detailed balance at the Tolman temperature $T_H/\sqrt f$~\cite{Hodgkinson2014}. Inserting it in Eq.~\eqref{eq:effective_channel} gives $k_{\rm Tol}=[\exp(\omega\sqrt f/T_H)-1]^{-1}$, which decreases monotonically with radius and thus precludes two peaks at the same occupation.

\subsection{Discord of the two pairs containing Bob's accessible mode}
 For $[\hat X,\hat Y]=i$ the covariance of the two-mode squeezed vacuum is~\cite{Simon1994QNM,adesso_fuentes_schuller_ericsson_2007}
\begin{equation}
 \sigma_{AB}(s)=\frac12
 \begin{pmatrix}
  \cosh(2s)I_2&\sinh(2s)Z_2\\
  \sinh(2s)Z_2&\cosh(2s)I_2
 \end{pmatrix},
 \label{eq:tmss_covariance}
\end{equation}
where $I_2= \operatorname{diag}(1,1)$, $Z_2=\operatorname{diag}(1,-1)$ and $s\geq0$ is the initial squeezing parameter.

 The transformation in Eq.~\eqref{eq:channel} has the symplectic matrix
\begin{equation}
 \mathcal T_{\BI\BII}(k)=
 \begin{pmatrix}
 \sqrt{1+k}\,I_2&\sqrt{k}\,Z_2\\
 \sqrt{k}\,Z_2&\sqrt{1+k}\,I_2
 \end{pmatrix}.
\end{equation}
With an independent vacuum input of covariance $I_2/2$, the full covariance in the order $(A,\BI,\BII)$ is
\begin{align}
 \sigma_{A\BI\BII}={}&
 \bigl[I_A\oplus\mathcal T_{\BI\BII}(k)\bigr]
 \bigl[\sigma_{AB}(s)\oplus\tfrac12I_2\bigr]\nonumber\\
 &\times\bigl[I_A\oplus\mathcal T_{\BI\BII}(k)\bigr]^{\mathrm T},
 \label{eq:tripartite_cov_transform}
\end{align}
where $I_A$ acts on Alice's quadratures. The three symplectic eigenvalues remain $1/2$, so the state is pure. For any pair $XY$ and the remaining mode $Z$, the symplectic eigenvalues of the pair are $1/2$ and $\sqrt{\det\sigma_Z}$, as can also be checked from Eq.~\eqref{eq:d_pm_def}. Writing $S_X=S(\rho_X)$ and $S_{XY}=S(\rho_{XY})$, we have $S_{XY}=S_Z$.

\begin{samepage}
Tracing over $\BII$ gives
\begin{equation}
 \sigma_{A\BI}=\begin{pmatrix}
 \mathcal A_{A\BI}&\mathcal C_{A\BI}\\
 \mathcal C_{A\BI}^{\mathrm T}&\mathcal B_{A\BI}
 \end{pmatrix},
 \label{eq:ABI}
\end{equation}
where
\begin{align*}
 \mathcal A_{A\BI}&=\tfrac12\cosh(2s)I_2,\\
 \mathcal B_{A\BI}&=\bigl[\tfrac12\cosh(2s)+k\cosh^2s\bigr]I_2,\\
 \mathcal C_{A\BI}&=\tfrac12\sqrt{1+k}\sinh(2s)Z_2.
\end{align*}
\end{samepage}

\begin{figure*}[!htp]
\centering
\begin{minipage}[b]{.48\textwidth}\raggedright\small (a)\par\centering\includegraphics[width=\linewidth,trim=9 74 102 60,clip]{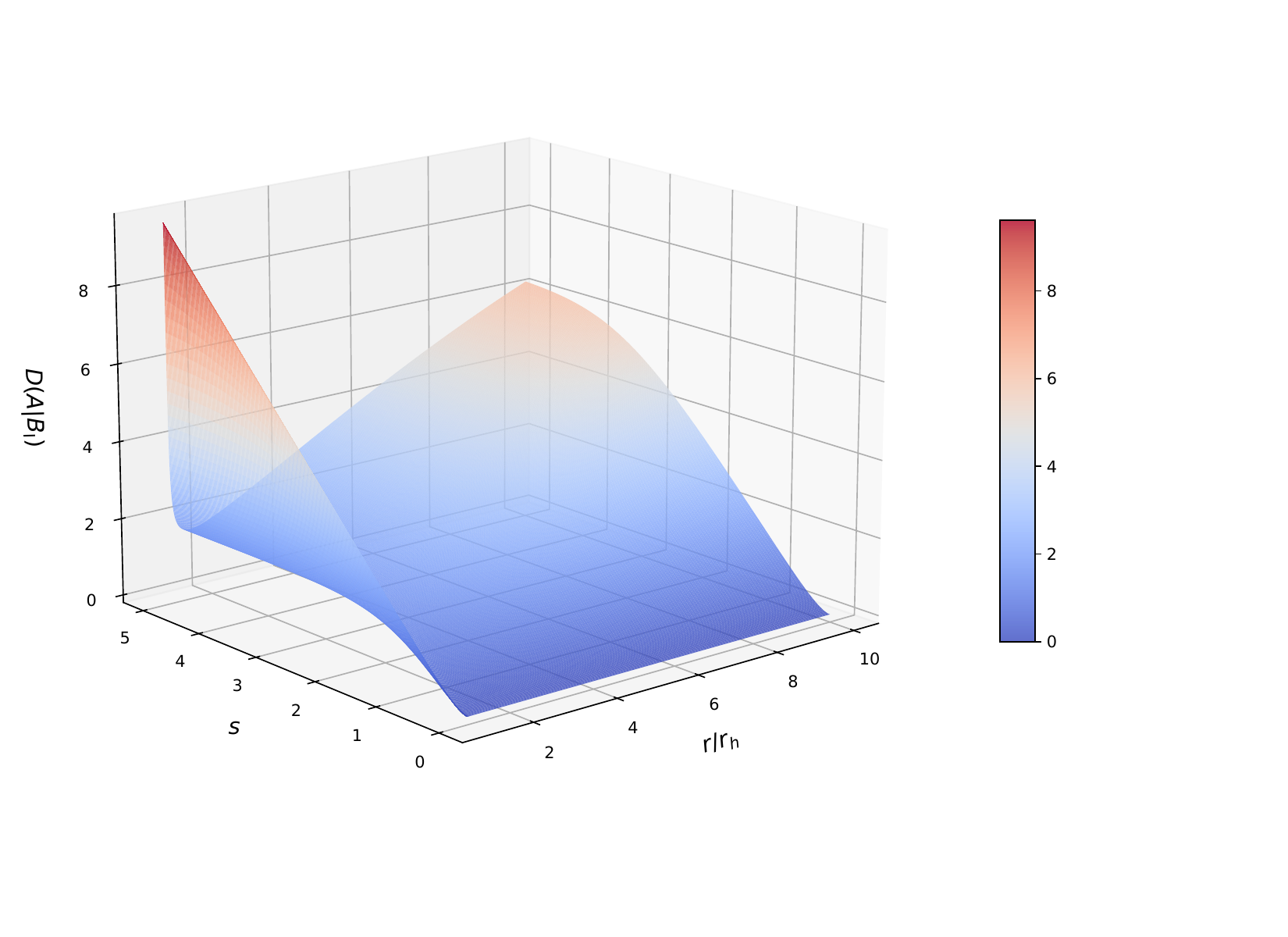}\end{minipage}\hfill\begin{minipage}[b]{.48\textwidth}\raggedright\small (b)\par\centering\includegraphics[width=\linewidth,trim=9 74 102 60,clip]{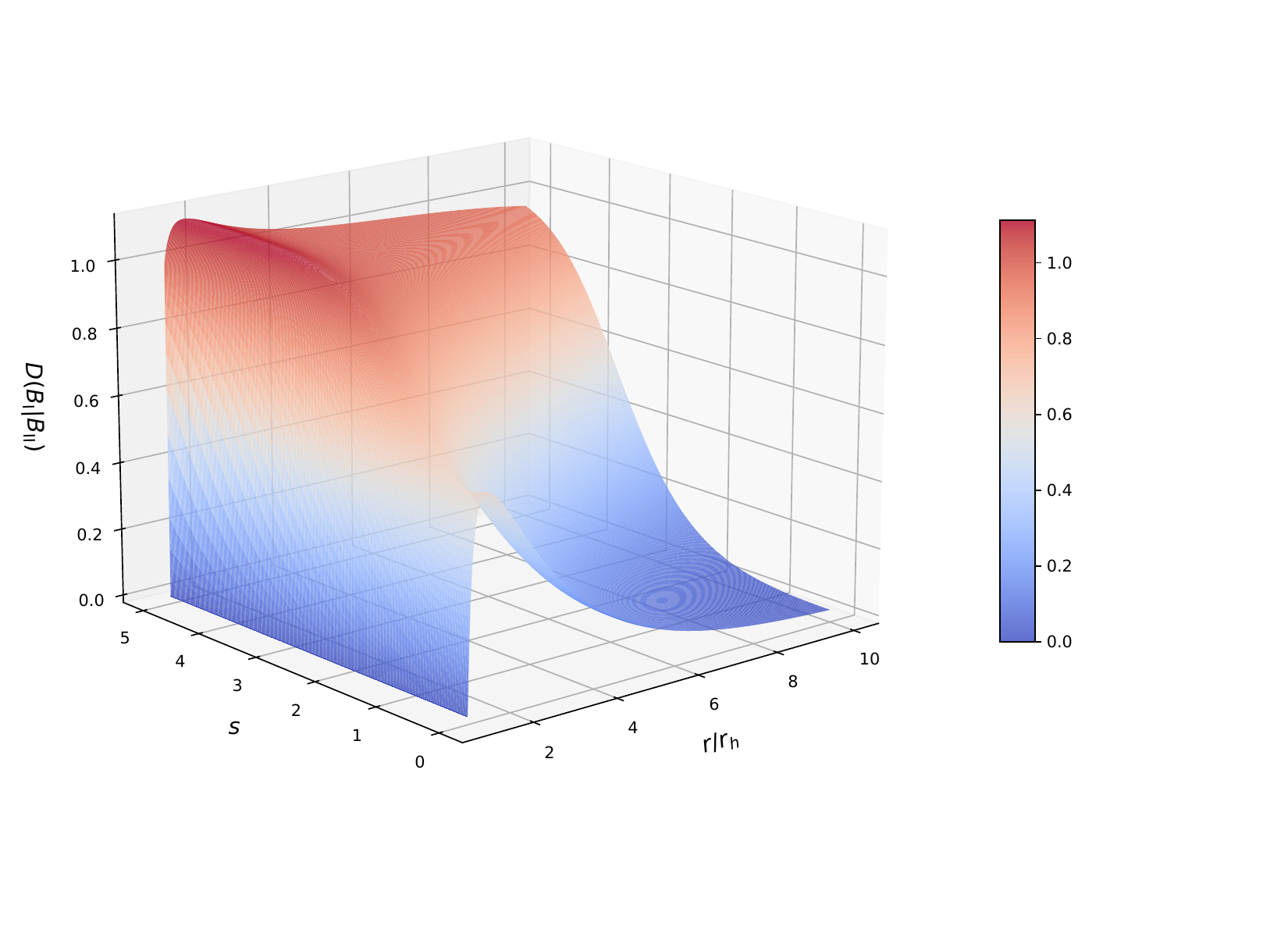}\end{minipage}
\caption{Squeezing dependence at $\DHH=100$ and $\omega r_h=1$. (a) $D(A|\BI)$ and (b) $D(\BI|\BII)$ versus $r/r_h$ and $s$.}\label{fig:surfaces}
\end{figure*}

The local blocks of Eq.~\eqref{eq:tripartite_cov_transform} give the three entropies through Eq.~\eqref{eq:h_function},
\begin{align}
 S_A&=h\bigl(\tfrac12+\sinh^2s\bigr),\nonumber\\
 S_{\BI}&=h\bigl(\tfrac12+\sinh^2s+k\cosh^2s\bigr),\nonumber\\
 S_{\BII}&=h\bigl(\tfrac12+k\cosh^2s\bigr).
 \label{eq:single_mode_entropies}
\end{align}

Pair creation adds the same number of quanta to both outputs, so their mean occupations differ by $\sinh^2s$ at every radius. For $A\BI$, the joint entropy is $S_{\BII}$ and heterodyne detection on $\BI$ leaves Alice in a pure state with covariance $I_2/2$. Measuring $A$ instead leaves $\BI$ with covariance $(1/2+k)I_2$. Equation~\eqref{eq:quantum_discord_sts} gives
\begin{align}
 D(A|\BI)&=S_{\BI}-S_{\BII},\label{eq:dAX}\\
 D(\BI|A)&=S_A-S_{\BII}+h\bigl(\tfrac12+k\bigr).\label{eq:dXA}
\end{align}

Both expressions tend to $S_A$ at the horizon. For $s,k>0$, the same increase in the two output occupations adds more entropy to the less populated mode $\BII$. Explicitly,
\begin{align}
	\frac{\partial_kD(A|\BI)}{\cosh^2s}={}&
	h'\bigl(\tfrac12+\sinh^2s+k\cosh^2s\bigr)\nonumber\\
	&-h'\bigl(\tfrac12+k\cosh^2s\bigr)<0,
\end{align}
since
\[
h'(x)=\ln\left(\frac{x+1/2}{x-1/2}\right)
\]
decreases with $x$. Using $h'(x)=\int_0^1dt/(x-1/2+t)$ in Eq.~\eqref{eq:dXA} gives
\begin{align}
	\partial_kD(\BI|A)={}&h'\bigl(\tfrac12+k\bigr)
	-\cosh^2s\,h'\bigl(\tfrac12+k\cosh^2s\bigr)\nonumber\\
	={}&-\int_0^1
	\frac{t\sinh^2s}
	{(k+t)(k\cosh^2s+t)}\,dt<0 .
	\label{eq:accessible_reverse_monotone}
\end{align}
Both discords are therefore smallest at $r_{\rm peak}$. In Fig.~\ref{fig:profiles}(b), increasing $\DHH$ deepens this minimum by raising the local temperature. The four curves converge at large radii because they share the same asymptotic occupation $k_\infty$, which is independent of $D_{\rm HH}$.

Tracing out $A$ leaves the two outputs with covariance
\begin{equation}
 \sigma_{\BI\BII}=\begin{pmatrix}
 \mathcal A_{\BI\BII}&\mathcal C_{\BI\BII}\\
 \mathcal C_{\BI\BII}^{\mathrm T}&\mathcal B_{\BI\BII}
 \end{pmatrix},
 \label{eq:BIBII}
\end{equation}
where
\begin{align}
 \mathcal A_{\BI\BII}&=\bigl[\tfrac12\cosh(2s)+k\cosh^2s\bigr]I_2,\nonumber\\
 \mathcal B_{\BI\BII}&=\bigl[\tfrac12+k\cosh^2s\bigr]I_2,\nonumber\\
 \mathcal C_{\BI\BII}&=\sqrt{k(1+k)}\cosh^2s\,Z_2.
 \label{eq:blocks}
\end{align}

Here the joint entropy is $S_A$, independent of the number of pairs produced. After heterodyne detection on $\BII$, the conditional variance of either quadrature of $\BI$ is $1/2+\sinh^2s/(1+k\cosh^2s)$. Measuring $\BI$ leaves $\BII$ in a pure state. The two discords are
\begin{align}
 D(\BI|\BII)&=S_{\BII}-S_A
 +h\!\left(\tfrac12+\frac{\sinh^2s}{1+k\cosh^2s}\right),\label{eq:dXY}\\
 D(\BII|\BI)&=S_{\BI}-S_A.\label{eq:dYX}
\end{align}
The second grows with $k$ because $\partial_k S_{\BI}>0$. In the first, the growth of $S_{\BII}$ outweighs the decrease in conditional entropy,
\begin{equation}
	\begin{aligned}
		&\frac{\partial_kD(\BI|\BII)}{\cosh^2s}
		={}h'\bigl(\tfrac12+k\cosh^2s\bigr)\\
		&-\frac{\sinh^2s}{(1+k\cosh^2s)^2}
		\ln\!\left(1+\frac{1+k\cosh^2s}{\sinh^2s}\right)>0.
	\end{aligned}
\end{equation}
Indeed, $\ln(1+1/x)>1/(1+x)$ and $\ln(1+x)<x$ for $x>0$ bound the first term from below and the magnitude of the second from above by the same quantity, $1/(1+k\cosh^2s)$.

Both discords of $\BI\BII$ therefore peak at $r_{\rm peak}$ [Fig.~\ref{fig:profiles}(c)]. The opposite radial trends in Fig.~\ref{fig:profiles}(b) and Fig.~\ref{fig:profiles}(c) indicate that the quantum atmosphere reduces the discord between $A$ and $B_{\mathrm I}$ while generating discord between the two outputs $B_{\mathrm I}$ and $B_{\mathrm{II}}$. The black-hole size also affects this redistribution. At fixed $r/r_h$, $\DHH$, and proper frequency, $\THH$ decreases as $1/r_h$. A larger black hole therefore produces fewer pairs in the selected mode, leaving more of the initial discord in $AB_{\mathrm I}$ and generating less discord between the outputs.

At $s=0$ Alice is uncorrelated with either output, yet Eqs.~\eqref{eq:dXY} and \eqref{eq:dYX} give
\begin{align}
	D(\BI|\BII)=D(\BII|\BI)
	=h\bigl(\tfrac12+k\bigr).
\end{align}
At $s=0$, the pair $AB_{\mathrm I}$ has zero discord in either measurement direction, whereas $B_{\mathrm I}B_{\mathrm{II}}$ retains a finite discord generated entirely by vacuum pair creation.

\begin{figure*}[!tp]
	\centering
	\includegraphics[width=.83\textwidth]{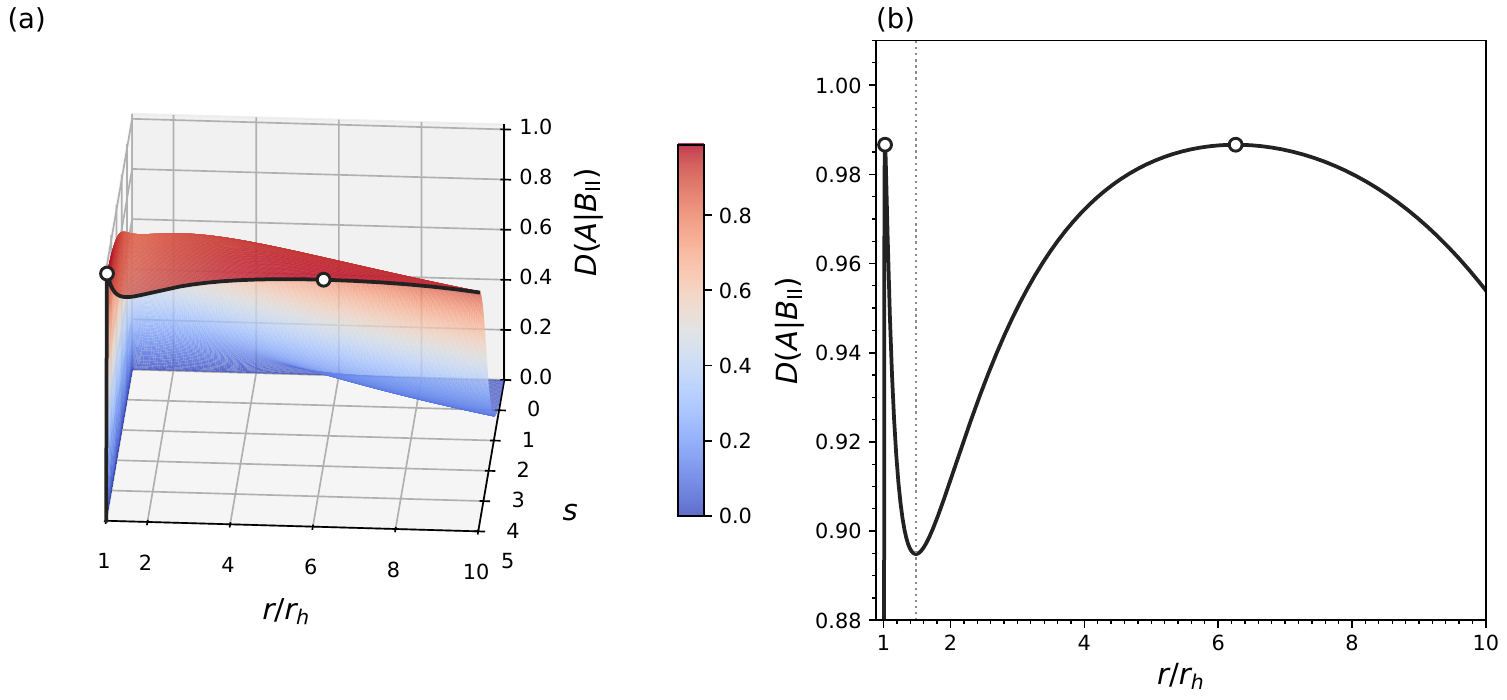}
 \caption{Discord $D(A|\BII)$ for $\DHH=100$ and $\omega r_h=1$. (a) Dependence on $r/r_h$ and $s$. (b) The black curve at $s=5$ on an enlarged vertical scale. Circles mark the maxima at $r/r_h\simeq1.02195$ and $6.26105$. The dotted line marks $r_{\rm peak}/r_h\simeq1.48272$.}
	\label{fig:split}
\end{figure*}

\subsection{Discord between Alice and the partner mode}
\begin{samepage}
Tracing over $\BI$ gives
\begin{equation}
 \sigma_{A\BII}=\begin{pmatrix}
 \mathcal A_{A\BII}&\mathcal C_{A\BII}\\
 \mathcal C_{A\BII}^{\mathrm T}&\mathcal B_{A\BII}
 \end{pmatrix},
 \label{eq:ABII}
\end{equation}
where
\begin{align*}
 \mathcal A_{A\BII}&=\tfrac12\cosh(2s)I_2,\\
 \mathcal B_{A\BII}&=\bigl[\tfrac12+k\cosh^2s\bigr]I_2,\\
 \mathcal C_{A\BII}&=\tfrac12\sqrt{k}\sinh(2s)I_2.
\end{align*}
\end{samepage}

For $A\BII$ the joint entropy is $S_{\BI}$. Heterodyne detection on any one mode leaves the other two in a pure conditional state, so their marginal entropies agree. We can therefore use the conditional terms already obtained in Eqs.~\eqref{eq:dXY} and \eqref{eq:dXA} to write
\begin{align}
 D(A|\BII)&=S_{\BII}-S_{\BI}
 +h\!\left(\tfrac12+\frac{\sinh^2s}{1+k\cosh^2s}\right),\label{eq:dAY}\\
 D(\BII|A)&=S_A-S_{\BI}+h\bigl(\tfrac12+k\bigr).\label{eq:dYA}
\end{align}
Both vanish when $s=0$ or $k=0$. Even for $s,k>0$ this pair is separable. In fact,
\begin{equation}
	\sigma_{A\BII}-\frac12 I_4
	=
	\begin{pmatrix}
		\sinh^2s & \sqrt{k}\sinh s\cosh s\\
		\sqrt{k}\sinh s\cosh s & k\cosh^2s
	\end{pmatrix}
	\otimes I_2.
\end{equation}
Since the matrix is positive semidefinite, the additional covariance can be interpreted as classical correlated displacements of the two modes. The state is therefore a mixture of product coherent states and is separable. This further illustrates that quantum discord complements entanglement by capturing quantum correlations that can persist even in separable states.

For $s,k>0$, measuring Alice gives
\begin{equation}
	\partial_kD(\BII|A)=
	\int_0^1
	\frac{\sinh^2s(1-t)}
	{(k+t)(\sinh^2s+k\cosh^2s+t)}
	\,dt>0.
	\label{eq:reversemonotone}
\end{equation}
Hence $D(\BII|A)$ peaks at $r_{\rm peak}$. For the opposite direction, Eq.~\eqref{eq:dAY} gives
\begin{align}
 \frac{\partial_kD(A|\BII)}{\cosh^2s}
 &=\ln\!\left(1+\frac{\tanh^2s}{k(1+k)\cosh^2s}\right)\nonumber\\
 &\quad-\frac{\sinh^2s}{(1+k\cosh^2s)^2}\nonumber\\
 &\qquad\times\ln\!\left(1+\frac{1+k\cosh^2s}{\sinh^2s}\right).
 \label{eq:stationary_explicit}
\end{align}
As $k$ grows, $S_{\BII}-S_{\BI}$ approaches zero from below. At the same time a measurement on $\BII$ leaves less uncertainty about Alice. The first effect dominates at small $k$ and the second at large $k$. For each $s>0$, the discord reaches its unique maximum at an optimal occupation $k_*$, where the two rates balance.
\begin{equation}
	\left.
	\frac{\partial D(A|\BII)}{\partial k}
	\right|_{k=k_*}=0.
	\label{eq:stationary}
\end{equation}
Appendix~\ref{app:unique} proves the uniqueness of
this solution and gives the bounds
\begin{equation}
	\frac{\sinh s}{\cosh^2s}
	<k_*<
	\frac{1}{\cosh s}.
\end{equation}

\subsection{Radial splitting of the discord maximum}
The occupation $k(r)$ increases from zero to $k_{\max}$ and then decreases toward $k_\infty$. It passes through the optimum $k_*$ at two distinct finite radii if and only if
\begin{equation}
	k_\infty<k_*<k_{\max}.
	\label{eq:peak}
\end{equation}
The two radii satisfy
\begin{equation}
	r_-<r_{\rm peak}<r_+.
\end{equation}
\begin{figure*}[!tp]
\centering\includegraphics[width=.97\textwidth]{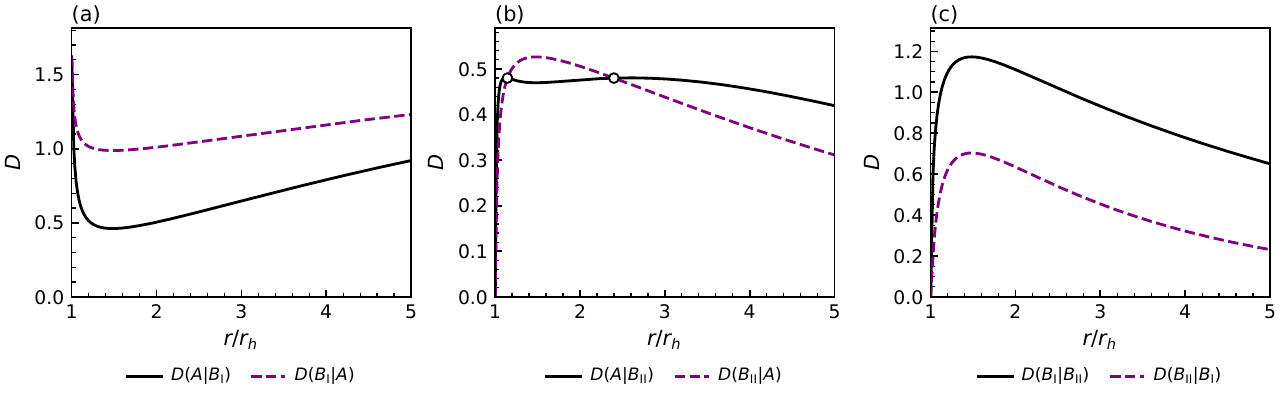}
\caption{Gaussian discord in both measurement directions for (a) $A\BI$, (b) $A\BII$, and (c) $\BI\BII$ at $s=1$, $\DHH=100$, and $\omega r_h=0.5$. The circles in (b) mark $k_{\times}\simeq0.58003$ at $r/r_h\simeq1.14456$ and $2.39941$.}\label{fig:directions}
\end{figure*}

At fixed $s$ the reduced state in Eq.~\eqref{eq:ABII} depends on radius only through $k$. The two maxima are therefore equal. Between them $k>k_*$, where $D(A|\BII)$ decreases with $k$. The temperature maximum therefore gives a local minimum of $D(A|\BII)$ and a maximum of $D(\BII|A)$.

For $k_*\geq k_{\max}$ there is a single maximum at $r_{\rm peak}$. At equality the peaks merge. For $k_*\leq k_\infty$ only the inner maximum remains at a finite radius. Beyond the minimum at $r_{\rm peak}$ the discord rises toward a value below the inner maximum if $k_*<k_\infty$, and toward the same height if $k_*=k_\infty$.

Inverting Eq.~\eqref{eq:effective_channel} gives the frequency interval for two peaks,
\begin{equation}
	\frac{\ln(1+1/k_*)}{4\pi}
	<
	\omega r_h
	<
	\frac{\THH(r_{\rm peak})}{4\pi T_H}
	\ln(1+1/k_*).
	\label{eq:band}
\end{equation}

As $\omega$ approaches the lower endpoint from within the interval, the outer peak recedes to infinity. Near the upper end both peaks approach the temperature maximum. For fixed $s$, $\DHH$, and $r_h$, expanding $k(r_\pm)=k_*$ to second order about a nondegenerate maximum gives
\begin{equation}
	 r_+-r_-\sim 2\sqrt{\frac{2(k_{\max}-k_*)}
		{-\partial_r^2 k(r_{\rm peak})}}
	\qquad (k_{\max}\downarrow k_*).
\end{equation}
We take the radial derivative at fixed $\omega$. At $r_{\rm peak}$, the temperature has zero radial slope, so the curvature of $k$ is determined by that of $\THH$. The distance between the two discord peaks therefore reflects the shape of the temperature profile near its maximum, while their common height is determined solely by the initial squeezing $s$.

Varying $s$ in Fig.~\ref{fig:split} shifts the optimum while leaving the radial profile of $k$ fixed. Numerically, $k_*$ crosses $k_{\max}$ twice, at $s_1\simeq0.09278$ and $s_2\simeq2.07082$. Between them, $k_*>k_{\max}$ and the discord has a single maximum, as in Fig.~\ref{fig:profiles}(d). For $s=5$, Fig.~\ref{fig:split}(b) shows two distinct peaks: a narrow one near the horizon and a much broader outer one. The two peaks have exactly the same height. As $s$ increases further, $k_*$ eventually falls below the finite asymptotic occupation $k_\infty$ at fixed $\DHH$ and $\omega r_h$. The outer peak then disappears, leaving only the inner peak at a finite radius.

The limit of large occupation at fixed squeezing is different. From the expansion for $x\to\infty$,
\begin{equation}
	h(x)=1+\ln(x-\tfrac12)+o(1),
\end{equation}
we find at fixed $s>0$ that
\begin{equation}
	D(A|\BI),\;D(A|\BII)\longrightarrow0
	\qquad (k\to\infty).
\end{equation}
Measuring Alice gives a common finite limit,
\begin{equation}
D(\BI|A),\;D(\BII|A)
\longrightarrow
\sinh^2s\,
\ln\!\left(1+\frac{1}{\sinh^2s}\right),
\end{equation}
whereas the discord between the outputs grows logarithmically in either direction,
\begin{equation}
	D(\BI|\BII),\;D(\BII|\BI)
	=\ln k+O(1).
\end{equation}

\begin{figure*}[!t]
\centering
\includegraphics[width=.89\textwidth]{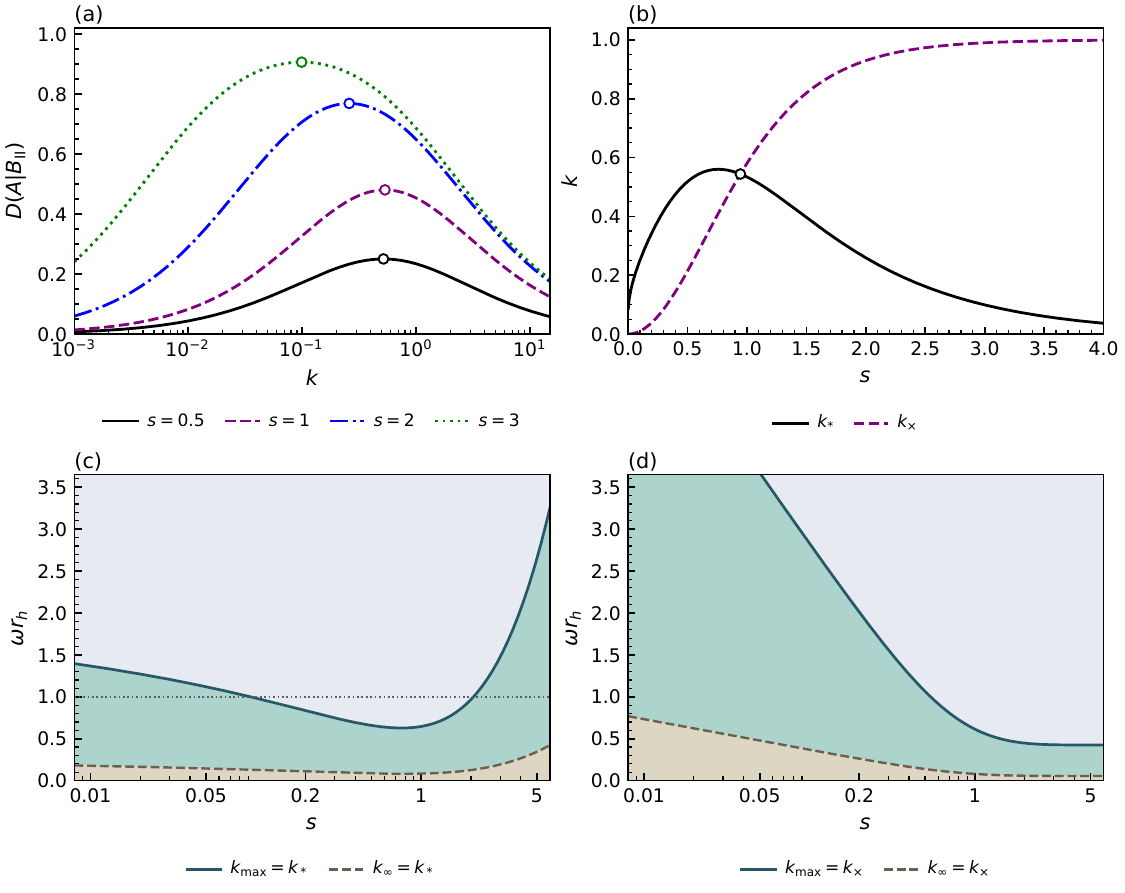}
\caption{(a) $D(A|B_{\mathrm{II}})$ as a function of $k$ for
	$s=0.5,1,2,3$. Circles mark the maxima.
	(b) The optimal occupation $k_*$ and the crossing occupation
	$k_\times=\tanh^2s$ as functions of $s$. Their intersection
	occurs at $s_0\simeq0.945085$. For $\DHH=100$ and
	$\omega r_h=0.5$, the two radii satisfying
	$k(r)=k_*=k_\times$ are $r/r_h\simeq1.12731$ and $2.54453$.
	(c,d) Parameter regions in the $(s,\omega r_h)$ plane for
	$\DHH=100$. The solid and dashed curves correspond to
	$k_{\max}=k_*$ and $k_\infty=k_*$ in (c), and
	$k_{\max}=k_\times$ and $k_\infty=k_\times$ in (d),
	respectively. The dotted line marks $\omega r_h=1$.}\label{fig:coincidence}
\end{figure*}

\section{Measurement direction and correlation redistribution}
The two measurement directions can yield markedly different discord values for the same state. This asymmetry is particularly striking for the separable pair $AB_{\mathrm{II}}$. In the limit $s\to\infty$, the optimal occupation satisfies $k_*\to0$, while $D(A|B_{\mathrm{II}})|_{k=k_*}\to1$ and $D(B_{\mathrm{II}}|A)|_{k=k_*}\to0$ (Appendix~\ref{app:unique}). Thus, even in the absence of entanglement, Gaussian discord can depend strongly on which mode is measured. We now examine how this measurement-direction asymmetry is related to the classical correlations and how their ordering changes with radius.
\subsection{Reversal of the discord ordering}
The crossing in Fig.~\ref{fig:directions}(b) reflects the competition between the classical correlations associated with the two measurement directions. Since the mutual information is symmetric,
\begin{equation}
 D(A|\BII)-D(\BII|A)=\mathcal J(\BII|A)-\mathcal J(A|\BII),
\end{equation}
where
\begin{equation}
	\mathcal J(X|Y)=\mathcal I(X:Y)-D(X|Y)
\end{equation}
is the Gaussian classical correlation and
\begin{equation}
	\mathcal I(A:B)=S_A+S_B-S_{AB}.
\end{equation}
is the mutual information. With $h(x)=\int_0^1\ln[1+(x-1/2)/t]\,dt$, the two classical correlations become
\begin{align}
 \mathcal J(A|\BII)&=\int_0^1\ln\!\left(
 1+\frac{k\sinh^2s\cosh^2s}{\sinh^2s+(1+k\cosh^2s)t}\right)dt,\nonumber\\
 \mathcal J(\BII|A)&=\int_0^1\ln\!\left(
 1+\frac{k\sinh^2s\cosh^2s}{(k+t)\cosh^2s}\right)dt .
\end{align}
For $s,k>0$ the two integrands have the same positive numerator inside the logarithm. The first denominator minus the second is $(\sinh^2s-k\cosh^2s)(1-t)$. Since the larger classical correlation corresponds to the smaller discord, $D(A|\BII)-D(\BII|A)$ has the sign of $\sinh^2s-k\cosh^2s$. Thus measuring the less populated mode gives the larger discord, with equality at
\begin{equation}
	k_{\times}=\tanh^2s.
	\label{eq:cross}
\end{equation}
At this occupation the local covariance blocks of $A$ and $\BII$ coincide. Both discords vanish at $k=0$ and are strictly positive for $s,k>0$ by Eqs.~\eqref{eq:positiveF} and \eqref{eq:reversemonotone}.

The number of reversals follows from the same radial profile as in Eq.~\eqref{eq:peak}. There are two for $k_\infty<k_{\times}<k_{\max}$ and one for $k_{\times}\leq k_\infty$. In the equality case the curves also approach one another at infinity. At $k_{\times}=k_{\max}$ they touch without reversing order, and for $k_{\times}>k_{\max}$ they remain apart throughout the exterior.

The temperature at a crossing is
\begin{equation}
	T_{\rm cross}=
	\frac{\omega}{\ln(1+\coth^2s)}.
\end{equation}
Two crossings require $T_H<T_{\rm cross}<\THH(r_{\rm peak})$, or
\begin{equation}
	\frac{\ln(1+\coth^2s)}{4\pi}
	<
	\omega r_h
	<
	\frac{T_{\rm HH}(r_{\rm peak})}{4\pi T_H}
	\ln(1+\coth^2s).
\end{equation}

Between the two marked radii in Fig.~\ref{fig:directions}(b), the mean occupation of $B_{\mathrm{II}}$ exceeds that of $A$, and consequently $D(B_{\mathrm{II}}|A)>D(A|B_{\mathrm{II}})$.

\begin{figure*}[!t]
\centering
\includegraphics[width=.99\textwidth]{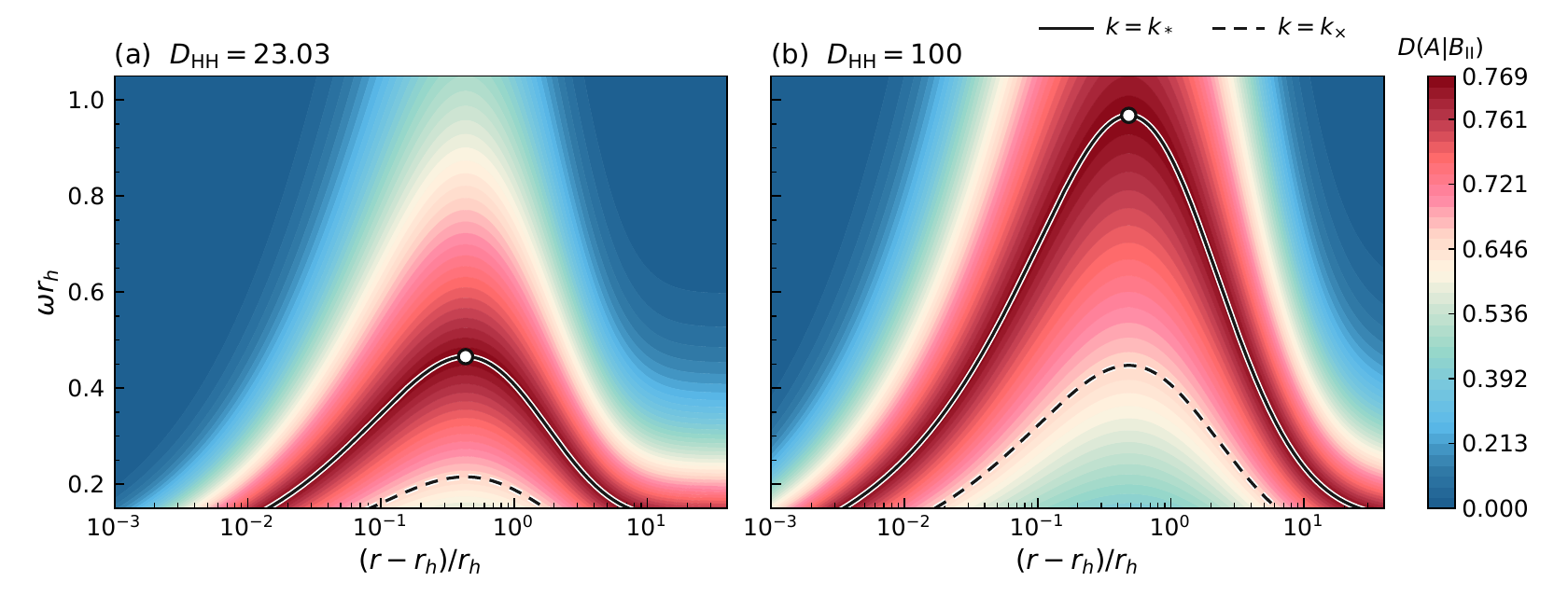}
\caption{Gaussian discord $D(A|\BII)$ at $s=2$ for (a) $\DHH=23.03$ and (b) $\DHH=100$. The solid and dashed curves give $k=k_*$ and $k=k_{\times}$, respectively. Open circles mark the merger of the radial maxima at $\omega r_h\simeq0.466$ and $0.968$. At $\omega r_h=0.4$ both panels exhibit two peaks, but only (b) exhibits two reversals. The horizontal axis is logarithmic.}\label{fig:ridges}
\end{figure*}

\subsection{Coincidence of maxima and crossings}
The radial maxima of $D(A|B_{\mathrm{II}})$ and the reversals of the discord ordering are determined by two different occupations, $k_*$ and $k_\times$. We now examine when these two features occur at the same radius. This requires $k_*=k_\times=\tanh^2s$. Substituting this condition into Eq.~\eqref{eq:stationary_explicit} gives
\begin{equation}
	\frac{\ln[2/(1+\tanh^2s)]}{1-\tanh^2s}
	=\tanh^2s\,\ln(1+\coth^2s).
	\label{eq:coincide}
\end{equation}
With $x=\tanh^2s$, the left side is
\begin{equation}
	\int_0^1
	\frac{dt}{1+x+(1-x)t}.
\end{equation}
It decreases from $\ln2$ to $1/2$ as $x$ runs from zero to one. The right side, $x\ln(1+1/x)$, increases from zero to $\ln2$. The unique solution is
\begin{equation}
	s_0\simeq0.945085.
\end{equation}
At $k=k_{\times}$ the sign of $\partial_kD(A|\BII)$ is that of the left side of Eq.~\eqref{eq:coincide} minus the right side. Thus $k_{\times}<k_*$ for $0<s<s_0$, whereas $k_{\times}>k_*$ for $s>s_0$~[Fig.~\ref{fig:coincidence}(b)]. When both occupations are reached twice, the larger occupation is reached closer to $r_{\rm peak}$ on each branch. Thus, for $s<s_0$, the two radii at which $k(r)=k_*$ (the discord maxima) lie between the two radii at which $k(r)=k_{\times}$ (the crossings). At $s=s_0$, each discord maximum coincides with a crossing. For $s>s_0$, the ordering is reversed: the two crossing radii lie between the two discord maxima.

 In Fig.~\ref{fig:coincidence}(c), the three regions from bottom to top correspond to $k_*<k_\infty$, $k_\infty<k_*<k_{\max}$, and $k_{\max}<k_*$, giving one inner peak, two radial peaks, and a single maximum at $r_{\rm peak}$, respectively. Similarly, in panel (d), the three regions correspond to $k_\times<k_\infty$, $k_\infty<k_\times<k_{\max}$, and $k_{\max}<k_\times$, giving one, two, and no reversals of the measurement-direction ordering, respectively. The two intermediate bands have the same ratio of upper to lower frequency boundaries, $\THH(r_{\rm peak})/T_H$, but occupy different regions because $k_*$ and $k_\times$ are generally unequal. Thus, the two effects need not occur together. In Fig.~\ref{fig:split}(b), $k_\infty<k_*<k_{\max}<k_\times$, so the radial profile reaches $k_*$ twice but never reaches $k_\times$. The discord therefore has two radial maxima without a reversal of its measurement-direction ordering. Conversely, when $k_\infty<k_\times<k_{\max}<k_*$, the profile reaches $k_\times$ twice but never reaches $k_*$, giving two reversals while the discord retains a single maximum at $r_{\rm peak}$. The dotted line at $\omega r_h=1$ provides a fixed-frequency cut through the two phase diagrams. As $s$ increases along this line, the system passes through four regimes: two radial discord peaks accompanied by two measurement-direction reversals; a single discord peak with two reversals; a single peak without reversals; and finally two discord peaks without reversals.

At a fixed radius $r>r_h$, let $\omega_*(r)$ maximize $D(A|\BII)$ as the proper frequency varies, and let $\omega_{\times}(r)$ be the frequency at which the two discords cross. Inverting Eq.~\eqref{eq:effective_channel} at the two occupations gives
\begin{equation}
	\frac{\omega_*(r)}{\omega_{\times}(r)}
	=\frac{\ln(1+1/k_*)}{\ln(1+\coth^2s)} .
\end{equation}
The temperature cancels at fixed $s$, so the two curves in Fig.~\ref{fig:ridges} have the same shape. Once $\omega_*/\omega_{\times}>\THH(r_{\rm peak})/T_H$, no frequency gives both two peaks and two reversals. This occurs at sufficiently large $s$ for any fixed $\DHH$, since $k_*\sim1/\cosh s$ while $k_{\times}\to1$.

\begin{figure*}[!t]
\centering
\includegraphics[width=.92\textwidth]{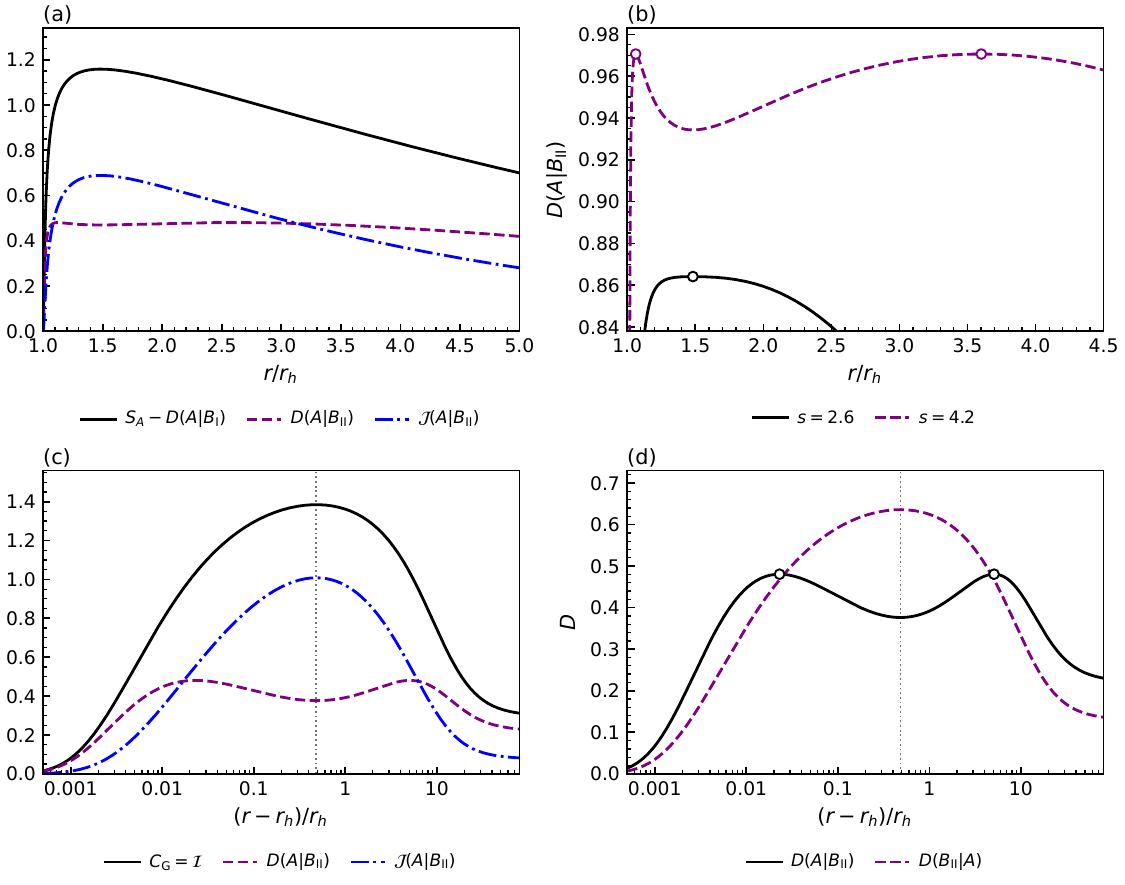}
\caption{Redistribution of correlations at $\DHH=100$. (a) Loss of $D(A|\BI)$ and its two contributions in Eq.~\eqref{eq:balance} for $s=1$ and $\omega r_h=0.5$. (b) Maxima of $D(A|\BII)$ (circles) at $\omega r_h=1.3$ for $s=2.6$ and $4.2$, shown on an enlarged vertical scale. (c) Gaussian coherence and its quantum and classical contributions. (d) Discord for each choice of measured mode. In (c) and (d), $s=1$, $\omega r_h=0.25$, and the dotted line marks $r_{\rm peak}$.}\label{fig:balance}
\end{figure*}

The solid and dashed curves in Fig.~\ref{fig:ridges} mark the conditions $k(r)=k_*$ and $k(r)=k_\times$, respectively. At a fixed $\omega r_h$, the intersections with the solid curve give the radii of the discord maxima, while those with the dashed curve give the radii where the two measurement directions yield equal discord. As $\omega r_h$ increases, the two radial maxima approach each other and eventually merge at $r_{\rm peak}$. The merger occurs at a higher frequency in panel (b) than in panel (a), showing that increasing $\DHH$ allows the two radial peaks to persist over a wider frequency range.

These two thresholds can be identified from the mean occupation of Bob's accessible mode $B_{\mathrm I}$, without measuring $B_{\mathrm{II}}$. For a known initial squeezing $s$ and a vacuum auxiliary input, its mean occupation is $\sinh^2s+k\cosh^2s$. At the discord maximum, $k=k_*$, it becomes $\sinh^2s+k_*\cosh^2s$. At the crossing, $k=k_\times=\tanh^2s$, it is exactly $2\sinh^2s$, twice the initial occupation. Thus, measurements of $B_{\mathrm I}$ at different radii provide a direct particle-number criterion for locating the radial maxima of $D(A|B_{\mathrm{II}})$ and the radii where the two measurement directions give equal discord.

\subsection{Redistribution of Alice's correlations}
The directional asymmetries of the discords for $AB_{\mathrm I}$ and $B_{\mathrm I}B_{\mathrm{II}}$ are directly related to the discords of $AB_{\mathrm{II}}$. In particular, Eqs.~\eqref{eq:dAX}--\eqref{eq:dXA} and \eqref{eq:dXY}--\eqref{eq:dYX} give
\begin{align}
 D(\BI|A)-D(A|\BI)&=D(\BII|A),\nonumber\\
 D(\BI|\BII)-D(\BII|\BI)&=D(A|\BII).
\end{align}
Both differences are positive for $s,k>0$, which fixes the ordering for the two pairs containing $\BI$. Rearranging these identities gives the cyclic balance
\begin{align}
 &D(A|\BI)+D(\BI|\BII)+D(\BII|A)\nonumber\\
 =&D(\BI|A)+D(\BII|\BI)+D(A|\BII).
\end{align}
 For the pure three-mode state, we have $S_{A\BI}=S_{\BII}$ and $S_{A\BII}=S_{\BI}$, while the amplifier leaves $S_A$ unchanged. Hence
\begin{equation}
 \mathcal I(A:\BI)+\mathcal I(A:\BII)=2S_A.
\end{equation}
To find the classical part of $\mathcal I(A:\BI)$, we use the conditional variance of Alice's quadratures after heterodyne detection on $\BI$,
\begin{equation}
	\tfrac12\cosh(2s)-
	\frac{(1+k)\sinh^2(2s)/4}
	{(1+k)\cosh^2s}
	=\tfrac12.
\end{equation}
The conditional state is pure, so $\mathcal J(A|\BI)=S_A$ for all $k$~\cite{Wu2023}. A thermal environment of occupation $n_e=\langle e^\dagger e\rangle>0$ adds $k n_e I_2$ to the covariance of $\BI$ while preserving its cross correlations with $A$. Heterodyne detection remains optimal, but the conditional variance becomes
\begin{equation}
	\tfrac12+
	\frac{k\sinh^2s\,n_e}
	{(1+k)\cosh^2s+k n_e}>\tfrac12,
\end{equation}
for $s,k>0$, reducing $\mathcal J(A|\BI)$ below $S_A$.

With the environment in the vacuum, the loss of $D(A|\BI)$ equals $\mathcal I(A:\BII)$. Since both marginals of $A\BII$ are thermal, their product is the closest incoherent Gaussian state in the local number basis~\cite{Xu2016Coherence}. For $s,k>0$ the Gaussian relative entropy of coherence thus satisfies~\cite{liu_wen_wang_2026}
\begin{align}
	C_{\rm G}(A\BII)&=\mathcal I(A:\BII)
	=S_A+S_{\BII}-S_{\BI},\nonumber\\
	\partial_k C_{\rm G}(A\BII)&=-\partial_kD(A|\BI)>0.
	\label{eq:coherencecontrol}
\end{align}
For a measurement on $\BII$, the loss splits into the two contributions plotted in Fig.~\ref{fig:balance}(a),
\begin{align}
 S_A-D(A|\BI)
 =D(A|\BII)+\mathcal J(A|\BII),\label{eq:balance}
\end{align}
where $\mathcal J(A|\BII)=S_A-h\bigl(\tfrac12+\sinh^2s/(1+k\cosh^2s)\bigr)$. 
\textbf{}
In Fig.~\ref{fig:balance}(b), increasing $s$ from $2.6$ to $4.2$ changes $D(A|\BII)$ from a single radial peak to two distinct peaks. Panels (c) and (d) show another feature. In panel (c), $D(A|\BII)$ has two radial maxima, while $\mathcal J(A|\BII)$ and $C_{\rm G}(AB_{\mathrm{II}})$ have a single maximum at $r_{\rm peak}$. From the inner discord maximum to $r_{\rm peak}$, $D(A|\BII)$ decreases, but the increase in $\mathcal J(A|\BII)$ is larger. Their sum, $C_{\rm G}(AB_{\mathrm{II}})$, therefore reaches its maximum at $r_{\rm peak}$. The discord $D(\BII|A)$ in panel (d) also reaches its maximum at this radius.

Combining Eqs.~\eqref{eq:coherencecontrol} and \eqref{eq:balance} gives the conservation law
\begin{equation}
 D(A|\BI)+C_{\rm G}(A\BII)=S_A.
\end{equation}

As $k$ increases, the discord between Alice and the accessible mode $B_{\mathrm I}$ decreases, while the total correlation between Alice and the partner $B_{\mathrm{II}}$ increases by exactly the same amount. For the state considered here, the Gaussian coherence of $AB_{\mathrm{II}}$ is exactly equal to this total correlation. Thus, the loss of discord in $AB_{\mathrm I}$ is accompanied by an equal gain in the Gaussian coherence of $AB_{\mathrm{II}}$. The quantum atmosphere therefore redistributes Alice's correlations between the two output modes rather than simply destroying them.

\section{Conclusions}
The maximum of the local effective temperature in the
Schwarzschild quantum atmosphere does not necessarily
coincide with the maximum of Gaussian discord.
For a measurement on the partner mode, the discord
between Alice and the partner reaches its maximum at
an occupation determined solely by the initial squeezing.
At fixed proper frequency, the same occupation can occur
at two distinct radii, giving rise to two equal maxima
of $D(A|\BII)$ on opposite sides of $r_{\rm peak}$.
The ordering of the two directional discords can also
reverse twice as the distance from the horizon increases.
A reversal occurs when Alice and the partner have equal
mean occupations. In general, this condition differs
from that for maximum discord, which explains why
either effect can occur in the absence of the other.
Only for $s\simeq0.945085$ can the two maxima coincide
with the two reversals.

The physical origin of the minimum between the two
discord peaks can be understood from the redistribution
of Alice's correlations. For an initial two-mode squeezed
vacuum and a vacuum auxiliary input, the loss of
$D(A|\BI)$ is exactly compensated by the gain in total
correlation between Alice and the partner at every
radius. As one moves away from the horizon from the
inner discord peak toward $r_{\rm peak}$, the classical
correlation $\mathcal J(A|\BII)$ increases more rapidly
than the mutual information, leaving a smaller fraction
of the latter as quantum discord. Consequently,
$D(A|\BII)$ reaches a local minimum precisely where
the local effective temperature and the total correlation
between Alice and the partner are both maximal.

\ifaps\begin{acknowledgments}\else\section*{Acknowledgments}\fi
This work is supported by the Natural Science Foundation of Hainan Province under Grant No. 125RC744 and by the China Scholarship Council (CSC).
\ifaps\end{acknowledgments}\fi
\appendix
\section{Uniqueness and height of the discord maximum}\label{app:unique}
At fixed $s>0$, the integral representation of $h$ rewrites Eq.~\eqref{eq:dAY} as
\begin{align}
 D(A|\BII)=\int_0^1\ln\!\biggl[1+
 &\frac{k\sinh^2s\cosh^2s\,(1-t)}
 {t(1+k\cosh^2s)}\nonumber\\[-1pt]
 &\times\frac{1}{\sinh^2s+k\cosh^2s+t}
 \biggr]dt .
 \label{eq:positiveF}
\end{align}
For fixed $0<t<1$, the derivative of the integrand with respect to $k$ has the sign of
\begin{equation}
 \sinh^2s+t-k^2\cosh^4s .
\end{equation}
This follows by differentiating $k/[(1+k\cosh^2s)(\sinh^2s+k\cosh^2s+t)]$. The derivative of the integral is positive for $0<k\leq\sinh s/\cosh^2s$ and negative for $k\geq1/\cosh s$.
To prove uniqueness between the bounds, set $k=e^u$ and $t=e^v$, with $v<0$. The fraction inside the logarithm in Eq.~\eqref{eq:positiveF} then has the form $e^{L(u,v)}$, with
\begin{align}
 L(u,v)={}&\ln(\sinh^2s\cosh^2s)+u-v
 \nonumber\\
 &+\ln(1-e^v)\nonumber\\
 &-\ln(1+e^u\cosh^2s)\nonumber\\
 &-\ln(\sinh^2s+e^u\cosh^2s+e^v).
\end{align}
The term $\ln(1-e^v)$ is concave, and each logarithm of a sum of exponentials enters with a minus sign. Hence $L$ is jointly concave. Differentiation shows that $z\mapsto\ln\ln(1+e^z)$ is increasing and concave, using $\ln(1+e^z)<e^z$. The transformed integrand $e^v\ln(1+e^{L(u,v)})$ is then jointly log-concave. By Pr\'ekopa's theorem~\cite{Saumard2014}, integration over $v<0$ preserves log-concavity in $u$. Two stationary points would force the discord to be constant between them, contrary to real analyticity for $k>0$ and the derivative signs above. Equation~\eqref{eq:stationary} therefore has exactly one solution.

For $0<t<1$, the factors $k\cosh^2s/(1+k\cosh^2s)$ and $\sinh^2s/(\sinh^2s+k\cosh^2s+t)$ lie between zero and one. The integrand in Eq.~\eqref{eq:positiveF} is bounded by $-\ln t$, giving $0<D(A|\BII)<1$ for $s,k>0$~\cite{gaositaizhongdeliangziyujingdianguanlian,Brunelli2015}. At the optimum, $\tanh s<k_*\cosh s<1$ implies $k_*\sim1/\cosh s$ as $s\to\infty$. Both factors tend to one, so dominated convergence gives $D(A|\BII)\to1$. At the same occupation $D(\BII|A)\to0$ by Eq.~\eqref{eq:dYA}, since $k_*\to0$ and $k_*\cosh^2s/\sinh^2s\to0$.

\ifaps\else\bibliographystyle{unsrtnat}\fi
\bibliography{ref}
\end{document}